\let\originalLaTeXlabel\label
\documentclass[10pt,twocolumn,preprintnumbers,superscriptaddress,aps,prl,nofootinbib]{revtex4-2}
\let\label\originalLaTeXlabel

\makeatletter
\@booleantrue\acknowledgments@sw
\makeatother

\usepackage[utf8]{inputenc}
\usepackage{amsmath,amssymb,mathtools}
\usepackage{graphicx}
\usepackage{booktabs,cellspace}
\usepackage{color}
\usepackage{hyperref}
\usepackage{xspace}
\usepackage[normalem]{ulem}
\usepackage{soul}
\usepackage{mathrsfs}
\usepackage[dvipsnames]{xcolor}
\usepackage{physics}
\usepackage{slashed}
\usepackage[compat=1.1.0]{tikz-feynman}
\tikzfeynmanset{warn luatex=false}
\ifluatex\else
  \pgfkeys{
    /graph drawing/node distance/.code={},
    /graph drawing/level distance/.code={},
    /graph drawing/sibling distance/.code={}
  }
\fi

\makeatletter 
\renewcommand\onecolumngrid{
\do@columngrid{one}{\@ne}%
\def\set@footnotewidth{\onecolumngrid}
\def\footnoterule{\kern-6pt\hrule width 1.5in\kern6pt}%
}
\makeatother

\newcommand{\CERNaff}{CERN, Theoretical Physics Department, CH-1211 Geneva 23, Switzerland}
\newcommand{\SIaff}{Theoretische Physik 1, Center for Particle Physics Siegen, Universit\"at Siegen, 57068 Siegen, Germany}
\renewcommand{\SIaff}{Theoretische Physik 1, Center for Particle Physics Siegen 
and \\ Cluster of Excellence ``Color meets Flavor'', 
Universität Siegen, 57068 Siegen, Germany}

\newcommand{\KITaff}{Institute for Theoretical Particle Physics, KIT, Wolfgang-Gaede-Straße 1, 76131 Karlsruhe, Germany}

\newlength{\FirstPageSavedHeight}
\makeatletter
\prepdef\@outputpage@tail{%
  \global\textheight=\FirstPageSavedHeight\relax
}
\makeatother

\begin{document}

\title{
  Resummation of double logarithms from soft-fermion exchange
}

\preprint{CERN-TH-2026-373}
\preprint{SI-HEP-2026-37}
\preprint{P3H-26-111}
\preprint{TTP26-050}

\author{Guido Bell} \affiliation{\SIaff}
\author{Philipp Böer} \affiliation{\CERNaff}
\author{Thorsten Feldmann} \affiliation{\SIaff}
\author{Dennis Horstmann} \affiliation{\KITaff}

\begin{abstract}
The all-order structure of Sudakov double logarithms in QCD scattering processes is well established at leading power in the high-energy expansion, where they originate from soft-gluon exchange. At subleading power, double logarithms also arise from soft-quark configurations, whose higher-order structure is comparatively poorly understood. In this Letter, we develop a systematic framework for resumming these corrections using asymptotic limits of renormalization-group equations for light-ray operators, providing an operator-based formulation that goes beyond conventional diagrammatic resummation techniques. We demonstrate the applicability of the method to Higgs-boson pair production via gluon fusion at high energies.
\end{abstract}
\maketitle
A characteristic feature of high-energy scattering amplitudes is the emergence of Sudakov double logarithms (DL), which originate from overlapping soft and collinear regions in virtual corrections. In gauge theories such as QED and QCD, these logarithms are known to exponentiate at leading power~\cite{Sudakov:1954sw,Korchemsky:1987wg}, with the exponent governed by the cusp anomalous dimension in the corresponding gauge-group representation. Beyond the leading term in the high-energy expansion, the structure of logarithmic corrections becomes considerably more intricate, even at the DL level. One important source of logarithmic enhancement at subleading power is soft-fermion exchange, which has been studied, for instance, in the helicity-suppressed light-quark contribution to the $H\to\gamma\gamma$ amplitude~\cite{Kotsky:1997rq,Liu:2017vkm,Liu:2019oav}. At leading non-vanishing power in the light-quark mass, the resulting DL series is obtained by dressing the exchange of a \emph{single} on-shell quark with soft-gluon radiation.

More generally, arbitrarily many soft-fermion exchanges can contribute to scattering amplitudes at high energies without further power suppression, in particular for $2\to2$ and higher-multiplicity partonic processes. Remarkably, the resummation of such contributions was already carried out in the 1960s for the QED process of muon-electron backward scattering~\cite{Gorshkov:1966qd,Gorshkov:1966ht}. Recently, we pointed out that a generalization of this mechanism underlies the so-called Feynman mechanism in the soft-overlap contribution to heavy-to-light $B$-meson transition form factors at large recoil~\cite{Bell:2024bxg,Bell:2026ktc}. By studying $B_c\to\eta_c$ transitions for non-relativistic bound states, we showed that the DL are determined by repeated soft-quark exchanges intertwined with soft-gluon radiation.

Soft-fermion exchange plays an important role in a wide range of energetic scattering processes, ranging from elementary QED amplitudes, such as the electron form factor and Bhabha scattering~\cite{Penin:2014msa,Penin:2016wiw}, to processes of relevance for the precision programme at the High-Luminosity LHC, such as Higgs-boson pair production~\cite{Jaskiewicz:2024xkd,Hu:2025hfc} or, more generally, mass-suppressed contributions, as well as hard-exclusive processes, including $B$-meson decays~\cite{Beneke:2017vpq,Feldmann:2022ixt,Bell:2024bxg,Bell:2026ktc}, deeply virtual Compton scattering~\cite{Schoenleber:2024ihr} and charmonium production~\cite{Bodwin:2014dqa,Chen:2025qgy}. Understanding the all-order structure of soft-fermion contributions is therefore essential for establishing a systematic description of power-suppressed effects in high-energy scattering reactions.

The conventional approach to resumming logarithmic corrections from \emph{multiple} soft-fermion exchanges relies on a diagrammatic analysis in which the relevant momentum configurations are identified in higher-order Feynman diagrams, leading to two-dimensional evolution equations~\cite{Gorshkov:1966qd,Delto:2025epy}. In operator-based approaches employing Soft-Collinear Effective Theory (SCET), the logarithmic enhancement from soft-fermion exchange manifests through endpoint divergences in convolutions of operator matrix elements with their coefficient functions. For processes involving a single soft-fermion exchange, these divergences can be circumvented by reorganising the factorization theorem using refactorization identities~\cite{Boer:2018mgl,Liu:2019oav}. However, how to extend this effective-theory approach to processes involving multiple soft-fermion exchanges remains an open question.

In this Letter, we develop an operator-based approach for resumming DL corrections from arbitrarily many soft-fermion exchanges. We show that their all-order structure is governed by asymptotic limits of anomalous dimensions of effective light-ray operators, provided that physical phase-space constraints are retained when evaluating their endpoint-sensitive inverse moments. We first introduce the method for the simpler example of muon-electron backward scattering, before discussing the general structure in QCD with intertwined soft-quark and soft-gluon effects. Finally, we apply the framework to Higgs-boson pair production via gluon fusion, obtaining new results for the associated DL corrections at subleading power in the high-energy expansion.

\section*{Double logarithms from endpoint-sensitive inverse moments}

We illustrate the method for energetic muon-electron backward scattering, which can be viewed as a prime example of the physics of soft-fermion exchange~\cite{Bell:2022ott}. For simplicity, we consider the exact backward limit, $e^-(p) \mu^-(\bar p) \to e^-(\bar p) \mu^-(p )$, with on-shell leptons in the limit $s \gg m_\mu^2 \gtrsim m_e^2$, and Mandelstam variables $t\approx -s$ and $u = 0$. We furthermore focus on the equal-mass limit $m_e=m_\mu\equiv m$. At DL accuracy, the amplitude takes the form
${\cal A} \simeq {\cal A}^{(0)} F_1$, where $F_1$ is a helicity-conserving form factor and ${\cal A}^{(0)}$ the Born amplitude.

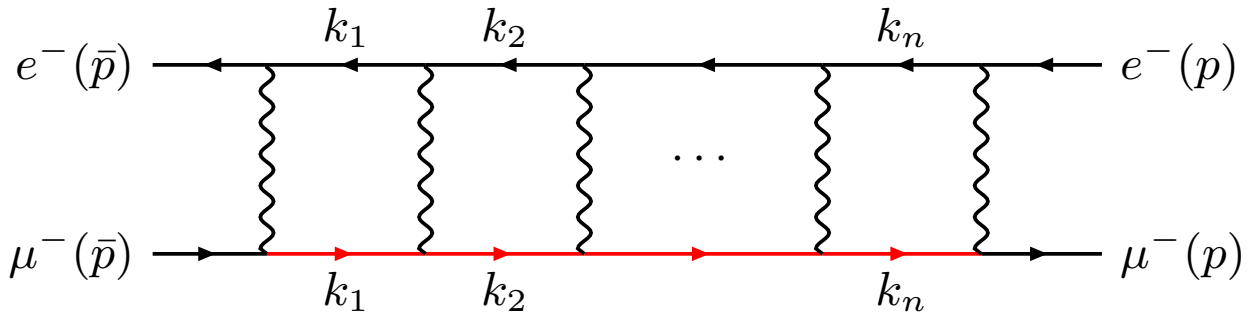
\begin{figure}[t]
	\centering
	\begin{tikzpicture}[x=0.84cm, line width=0.70pt]
		\tikzfeynmanset{arrow size=0.75pt}
		\begin{feynman}
			\vertex (top-left) at (0,1.25);
			\vertex (top-first) at (0.9,1.25);
			\vertex (top-second) at (2.15,1.25);
			\vertex (top-third) at (3.4,1.25);
			\vertex (top-fourth) at (5.275,1.25);
			\vertex (top-last) at (6.525,1.25);
			\vertex (top-right) at (7.475,1.25);
			\vertex (bottom-left) at (0,0);
			\vertex (bottom-first) at (0.9,0);
			\vertex (bottom-second) at (2.15,0);
			\vertex (bottom-third) at (3.4,0);
			\vertex (bottom-fourth) at (5.275,0);
			\vertex (bottom-last) at (6.525,0);
			\vertex (bottom-right) at (7.475,0);
			
			\diagram*{
				(top-right) -- [fermion] (top-last)
				-- [fermion] (top-fourth) -- [fermion] (top-third)
				-- [fermion] (top-second) -- [fermion] (top-first)
				-- [fermion] (top-left),
				(bottom-left) -- [fermion] (bottom-first)
				-- [fermion, red] (bottom-second) -- [fermion, red] (bottom-third)
				-- [fermion, red] (bottom-fourth) -- [fermion, red] (bottom-last)
				-- [fermion] (bottom-right),
				(top-first) -- [photon] (bottom-first),
				(top-second) -- [photon] (bottom-second),
				(top-third) -- [photon] (bottom-third),
				(top-fourth) -- [photon] (bottom-fourth),
				(top-last) -- [photon] (bottom-last),
			};
		\end{feynman}
		\node[left] at (top-left) {$e^-(\bar{p})$};
		\node[left] at (bottom-left) {$\mu^-(\bar{p})$};
		\node[right] at (top-right) {$e^-(p)$};
		\node[right] at (bottom-right) {$\mu^-(p)$};
		\node[above] at ($(top-first)!0.5!(top-second)$) {$k_1$};
		\node[above] at ($(top-second)!0.5!(top-third)$) {$k_2$};
		\node[above] at ($(top-fourth)!0.5!(top-last)$) {$k_n$};
		\node[below] at ($(bottom-first)!0.5!(bottom-second)$) {$k_1$};
		\node[below] at ($(bottom-second)!0.5!(bottom-third)$) {$k_2$};
		\node[below] at ($(bottom-fourth)!0.5!(bottom-last)$) {$k_n$};
		\node at ($(top-third)!0.5!(bottom-fourth)$) {$\cdots$};
	\end{tikzpicture}
	\caption{Diagrams that determine the DL series in muon-electron backward scattering. Note that the electron line has been twisted for illustrative purposes, and that the loop momenta obey the ordering condition~\eqref{eq:strongordering}. The on-shell soft-fermion configurations are shown in red.}
	\label{fig:em:ladder}
\end{figure}

For exact backward kinematics, Sudakov-type DL from soft-photon exchange cancel in the amplitude. In Feynman gauge, the complete information on the DL series is contained in the diagrams shown in Fig.~\ref{fig:em:ladder}, in which all muon (or electron) propagators go on-shell and all photon propagators become eikonal. With two light-like reference vectors $n_\pm$ along the scattering axis, normalized to $n_+n_-=2$, the light-cone momenta of the exchanged leptons obey the strong-ordering condition,
\begin{align}
\label{eq:strongordering}
    &\frac{m^2}{\sqrt{s}} \approx n_+ \bar{p} \ll n_+ k_1 \ll \dots \ll n_+ k_n \ll n_+ p \approx \sqrt{s}, \nonumber \\
    &\frac{m^2}{\sqrt{s}} \approx n_- p \ll n_- k_n \ll \dots \ll n_- k_1 \ll n_- \bar{p} \approx \sqrt{s} \,. 
\end{align} 
After integrating over the transverse components and accounting for the discontinuities associated with the lepton propagators, $(n_+k_i)(n_-k_i)\geq m^2$, this gives rise to nested integrals that yield the all-order DL result~\cite{Gorshkov:1966qd,Gorshkov:1966ht}
\begin{equation}
\label{eq:BesselI1}
    F_1 \simeq \frac{I_1(2\sqrt{z})}{\sqrt{z}} \,, \quad \text{with} \,\, z = \frac{\alpha}{2\pi} \ln^2 \frac{m^2}{s} \,,
\end{equation}
and $I_1$ is the modified Bessel function of the first kind. Interestingly, in contrast to Sudakov suppression, repeated soft-fermion exchange leads to an exponential enhancement, $F_1 \approx\frac{1}{2\sqrt{\pi}} \frac{e^{2\sqrt{z}}}{z^{3/4}}$, in the high-energy limit $z\to\infty$.

The SCET analysis of this process yields a factorization formula~\cite{Bell:2022ott},
\begin{align}
\label{eq:facTheorem}
    F_1 \simeq \, &\int_0^1 \frac{\dd x}{x} \int_0^1 \frac{\dd y}{y} \, H(xys) \, f_c(x) \,  f_{\bar{c}}(y) \,,
\end{align}
that involves a hard matching function $H$, and collinear functions $f_c$ and $f_{\bar{c}}$ that describe radiation along the $n_\pm$ directions. We note that this formula only holds for bare quantities, and that both convolution integrals develop endpoint divergences in the limits $x,y \to 0$ that require, in addition to dimensional regularization, a rapidity regulator that can be conveniently chosen to render additional contributions scaleless to all orders (see~\cite{Bell:2022ott} for details). The collinear function $f_c(x)$ is defined through the flavour-off-diagonal forward matrix element of a leading-twist light-ray operator,
\begin{align}
    &\bra{\mu^-(p)} \,\bar{\chi}_c^{(\mu)}(\tau n_+) \frac{\slashed{n}_+}{2} 
		P_{R(L)} \,\chi^{(e)}_c(0) \,\ket{e^-(p)}  \nonumber \\
    &\qquad\qquad \simeq \big[\bar{u}_\xi^{(\mu)} \frac{\slashed{n}_+}{2} P_{R(L)} u_\xi^{(e)}\big] \, \int \!\dd x\, e^{ix\tau n_+p} \, f_c(x)  \,,
    \label{eq:phicdef}
\end{align}
where $\chi_c$ denotes the leading-power SCET building block, $P_{R,L}=(1\pm\gamma_5)/2$ are the chiral projectors, and $u_\xi^{(\ell)}$ refer to the leading SCET spinors. The anti-collinear function $f_{\bar{c}}$ is defined analogously. In~\eqref{eq:facTheorem} and~\eqref{eq:phicdef}, we dropped helicity-flipping contributions, which are irrelevant in the DL approximation. 

The key observation underlying our approach connects the mechanism displayed in Fig.~\ref{fig:em:ladder} with the factorization formula in~\eqref{eq:facTheorem}. Since the collinear functions obey single-logarithmic DGLAP evolution, the DL must originate from their endpoint-sensitive inverse moments for \mbox{$x,y\ll 1$}. The boundary conditions in~\eqref{eq:strongordering} suggest, moreover, that these moments must be defined with appropriate cutoffs. 

As the corrections are generated from the overlap of the collinear and anti-collinear momentum regions, it is furthermore possible to absorb the entire DL series into a single contribution. Setting \(f_{\bar{c}}^{(0)}(y)=\delta(1-y)\) and \(H^{(0)}(xys)=1\) to their tree-level values, we obtain
\begin{equation}
\label{eq:emu:invmoment}
    F_1(\kappa;\mu) \simeq \int_\kappa^1 \! \frac{\dd x}{x} \, f_c(x;\mu) \,,
\end{equation}
which yields the desired form factor for $\kappa=m^2/s$  and $\mu^2=s$. The value for $\kappa$ reflects the lower cutoff on the large collinear momentum component according to~\eqref{eq:strongordering}, whereas the maximal collinear virtuality is set by the hard scale $\sqrt{s}$. We stress that~\eqref{eq:emu:invmoment} ties the DL series from multiple soft-fermion exchanges to the standard RG evolution of collinear light-ray operators, which is the main result of our analysis.

We now illustrate how the known DL series is generated in this approach. To this end, we evolve the collinear function $f_c(x;\mu)$ to $\mu=\sqrt{s}$ using the one-loop kernel of the leading-twist operator in~\eqref{eq:phicdef},
\begin{equation}
\label{eq:fcRGE}
    \frac{\dd f_c(x;\mu)}{\dd \ln \mu} = \frac{\alpha}{\pi} \int\limits_x^1 \frac{\dd z}{z} \left[ \frac{1+z^2}{1-z} \right]_+ f_c\left(\frac{x}{z}; \mu\right) \,,
\end{equation}
with the familiar fermion-to-fermion splitting kernel. In the DL approximation, it is furthermore sufficient to consider the asymptotic limit $x\to 0$  of the renormalization-group (RG) equation,
\begin{equation}
\label{eq:softsplitting}
    \int\limits_x^1 \frac{\dd z}{z} \left[ \frac{1+z^2}{1-z} \right]_+ f_c\left(\frac{x}{z}; \mu\right) \simeq \int\limits_x^1 \frac{\dd y}{y} \, f_c\left(y; \mu\right) \,.
\end{equation}
Each iteration of the evolution kernel then generates a large logarithm $\ln(1/x)$, which must be resummed together with the logarithm from the evolution in $\mu$. Note that the right-hand side of~\eqref{eq:softsplitting} is precisely the endpoint-sensitive moment from~\eqref{eq:emu:invmoment}.

One easily verifies that the form factor in~\eqref{eq:emu:invmoment} reproduces the known evolution equation underlying the diagrammatic resummation approach~\cite{Gorshkov:1966qd,Gorshkov:1966ht,Delto:2025epy}. Taking derivatives with respect to $\ln\kappa$ and $\ln\mu$, one obtains 
\begin{equation}
\label{eq:DEkmu}
    \left(\frac{\dd^2}{\dd \ln \kappa \, \dd \ln \mu}
    + \frac{\alpha}{\pi} \right) F_1(\kappa;\mu) = 0 \,,
\end{equation}
and the corresponding boundary conditions become
\begin{equation}
    F_1(\kappa=1;\mu) = 1 \,, \qquad
    f_c(x;\mu=m/\sqrt{x}) = \delta(1-x) \,.
\end{equation}
While the one-loop evolution kernel is obtained from standard $\overline{\mathrm{MS}}$ operator renormalization, the boundary conditions are dictated by the physical integration domain. The first condition implies the absence of DL corrections whenever the cutoff on the longitudinal momentum components is not parametrically small, and the second condition reflects the threshold for the on-shell condition $(n_+k)(n_-k)\geq m^2$, for a collinear system with $n_+k=x\sqrt{s}$ and virtuality $(n_+p)(n_-k)=\mu^2$. The solution to~\eqref{eq:DEkmu} becomes
\begin{equation}
    F_1(\kappa;\mu) = I_0\left(2\sqrt{Z}\right)
    - \frac{\ln \frac{1}{\kappa}}{\ln \frac{\mu^2}{m^2}} I_2\left(2\sqrt{Z}\right) \,,
\end{equation}
with $Z=\frac{\alpha}{2\pi} \ln \frac{\mu^2}{m^2} \ln \frac{1}{\kappa}$. Setting $\kappa=m^2/s$  and $\mu=\sqrt{s}$, one recovers the DL result in~\eqref{eq:BesselI1}.

In summary, the DL associated with multiple soft-fermion exchanges are reconstructed in our approach from a single region using standard RG techniques supplemented by physical boundary conditions. The essential steps are the identification of the relevant effective operators through power counting and tree-level matching, the derivation of their asymptotic evolution equations from  the corresponding $\overline{\text{MS}}$ anomalous dimensions, and the implementation of the appropriate boundary conditions. This provides a systematic, operator-based framework for resummation without the need to identify the relevant diagrammatic configurations at higher orders.  We have verified that this framework can be extended to capture the next-to-double-logarithmic corrections obtained in~\cite{Delto:2025epy,Delto:2026cht} for the equal-mass case, although this extension is beyond the scope of this Letter.

\section*{The general case}

For general QCD processes, the framework must be extended to account for non-Abelian contributions, operator mixing and the interplay with other sources of DL corrections from soft-gluon effects. We illustrate these additional features using the example of $B_c\to\eta_c$ form factors at large recoil in the limit $m_b\gg m_c\gg\Lambda_{\rm QCD}$ that was considered before in~\cite{Bell:2024bxg,Bell:2026ktc}.

$B_c\to\eta_c$ form factors provide a perturbatively calculable setting for studying the dynamics of heavy-to-light transitions at large recoil. In the considered approximation, both mesons can be treated as non-relativistic bound states, with the charm mass providing a perturbative infrared scale~\cite{Bell:2005gw,Bell:2006PhD}. Specifically, we consider the transition matrix element of a flavour-changing current
\begin{align}
    \label{eq:soft-overlap}
    F \equiv \frac{1}{2E_\eta} \bra{\eta_c} \bar{c} \Gamma b \ket{B_c} \,, \quad \text{with} \quad \Gamma = \frac{\slashed{n}_+ \slashed{n}_-}{4} \,,
\end{align}
where $n_-$ points into the direction of the energetic $\eta_c$ meson. The Dirac structure $\Gamma$ is chosen to isolate the universal soft-overlap contribution of the form factor, which leads to endpoint-divergent convolution integrals in SCET. At large recoil, this matrix element receives DL corrections in $L=\ln(2\gamma)$, where $\gamma=E_\eta/m_\eta\gg1$
is the boost factor of the $\eta_c$ meson in the $B_c$ rest frame.

\begin{figure}[t]
	\centering
	\begin{tikzpicture}[x=0.84cm, line width=0.70pt,
	gluon coil/.style={decorate, decoration={coil, amplitude=2.4pt,
			aspect=0.85, segment length=4.197pt}}]
	\tikzfeynmanset{arrow size=0.75pt}
	\begin{feynman}
		\vertex (bc-active) at (0,1.25);
		\vertex (spectator-left) at (0,0);
		\vertex (current) at (1.25,1.25);
		\vertex (active-right) at (7.225,1.25);
		\vertex (spectator-right) at (7.225,0);
		\vertex (top-first) at (2.5,1.25);
		\vertex (top-second) at (4.375,1.25);
		\vertex (top-branch) at (5.8,1.25);
		\vertex (gluon-junction) at (5.8,0.625);
		\vertex (bottom-first) at (2.5,0);
		\vertex (bottom-second) at (4.375,0);
		\vertex (branch-left) at (5.175,0);
		\vertex (branch-right) at (6.425,0);
		
		\diagram*{
			(current) -- [fermion] (top-first) -- [fermion] (top-second)
			-- [fermion] (top-branch) -- [fermion] (active-right),
			(spectator-right) -- [fermion] (branch-right)
			-- [fermion, red] (branch-left) -- [fermion, red] (bottom-second)
			-- [fermion, red] (bottom-first) -- [fermion] (spectator-left),
		};
	\end{feynman}
	\draw[gluon coil, decoration={mirror}] (top-first) -- (bottom-first);
	\draw[gluon coil, decoration={mirror}] (top-second) -- (bottom-second);
	\draw[gluon coil, decoration={mirror, segment length=3.912pt}]
	(top-branch) -- (gluon-junction);
	\draw[gluon coil, decoration={mirror, segment length=4.252pt}]
	(gluon-junction) -- (branch-left);
	\draw[gluon coil, decoration={segment length=4.252pt}]
	(gluon-junction) -- (branch-right);
	\draw ([yshift=0.8pt]bc-active) -- ([yshift=0.8pt]current);
	\draw ([yshift=-0.8pt]bc-active) -- ([yshift=-0.8pt]current);
	\coordinate (heavy-arrow) at ($(bc-active)!0.5!(current)$);
	\fill ([xshift=-2.15pt,yshift=-1.65pt]heavy-arrow)
	-- ([xshift=2.15pt]heavy-arrow)
	-- ([xshift=-2.15pt,yshift=1.65pt]heavy-arrow) -- cycle;
	\draw[dashed] (current) -- ++(0,0.75);
	\fill (current) ++(-1.8pt,-1.8pt) rectangle ++(3.6pt,3.6pt);
	\node at ($(top-first)!0.5!(bottom-second)$) {$\cdots$};
	\node[left] at (bc-active) {$b(p_b)$};
	\node[left] at (spectator-left) {$\bar c(\ell)$};
	\node[right] at (active-right) {$c(p_1)$};
	\node[right] at (spectator-right) {$\bar c(p_2)$};
\end{tikzpicture}
	\caption{Ladder diagrams featuring repeated soft-quark exchanges (in red) in $B_c\to\eta_c$ form factors at large recoil. The boundary conditions in~\eqref{eq:Bcboundaries} are set by the spectator-quark momenta $\ell^\mu = m_c (n_-^\mu + n_+^\mu)/2$ and $p_2^\mu=\gamma m_c n_-^\mu + m_c/(4\gamma) n_+^\mu$.}
	\label{fig:Bcladder}
\end{figure}
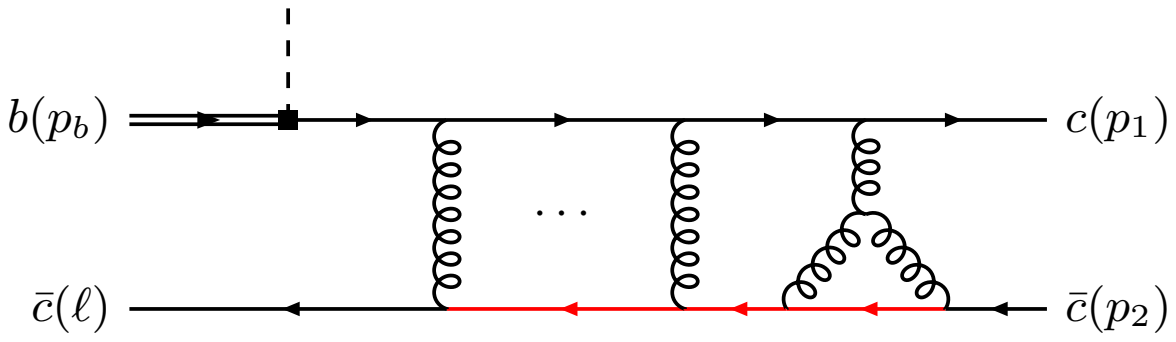

As was shown in~\cite{Bell:2024bxg}, the form factor receives DL corrections from two different sources. First, soft-gluon exchanges at the heavy-to-light vertex exponentiate into an overall multiplicative Sudakov factor. The remaining DL arise from repeated soft-quark exchanges intertwined with soft-gluon radiation within each rung of the ladder diagrams in Fig.~\ref{fig:Bcladder}. Similar to the previous example, their origin in the relevant overlap region allows us to reconstruct these corrections from either of the two low-energy sectors. We focus here on the soft sector and show that the DL can be derived from the asymptotic scale evolution of two-particle $B_c$-meson light-cone distribution amplitudes (LCDA). In contrast to the matrix element in~\eqref{eq:phicdef}, these LCDA exhibit DL arising from the cusp between a time-like and a light-like Wilson line.

Evaluating the relevant matching coefficients and $\eta_c$ LCDA at tree level, the starting point of our analysis -- the analog of~\eqref{eq:emu:invmoment} -- becomes 
\begin{multline}
\label{eq:softoverlap_soft}
    \frac{F(\kappa;\mu)}{F^{(0)}}
    \simeq \frac{3}{5}\,e^{-\frac{\alpha_s C_F}{4\pi}L^2}
    \bigg\{g^-(\kappa;\mu) \\
    +\left(1-\frac{C_A}{3C_F}\right)g^+(\kappa;\mu)
    -\frac{C_F-C_A}{3C_F}\bigg\}\,,
\end{multline}
where $F^{(0)}$ denotes the tree-level form factor, and
$g^+$ and $g^-$ are endpoint-sensitive inverse moments of $B_c$-meson LCDA. As we shall see, this relation features all the generalizations mentioned at the beginning of this section -- non-Abelian,  operator-mixing and soft-gluon effects. 

We start from the definition of the cutoff moment, 
\begin{align}
\label{eq:Bc:gplus}
    g^+(\kappa;\mu) &\equiv
    \int_\kappa^\infty\!\dd\omega\,
    \frac{m_c^2}{\omega^2}\,
    \tilde{\phi}_B^+(\omega;\mu)\,,
\end{align}
in terms of a subtracted LCDA $\tilde{\phi}_B^+\equiv e^{\frac{\alpha_s C_F}{2\pi}\ln^2(\mu/m_c)}\phi_B^+$. The subtraction removes the soft contribution to the global Sudakov factor in~\eqref{eq:softoverlap_soft}. The definition of $g^-$ in~\eqref{eq:gm} follows similarly from the first inverse moment of $\tilde{\phi}_B^-$. The last term in~\eqref{eq:softoverlap_soft} arises from the endpoint-finite first inverse moment of $\tilde{\phi}_B^+$, which equals unity in the DL approximation (see App.~\ref{sec:supp:BLCDAs} for further details). The physical form factor is then recovered by evaluating the cutoff moments at $\kappa=n_-p_2=m_c/(2\gamma)$ and hard-collinear virtuality $\mu^2=2\gamma m_c^2$. 

We focus on $g^+$ here and defer the discussion of $g^-$, whose evolution is complicated by mixing with two- and three-particle LCDA, to App.~\ref{sec:supp:BLCDAs}. The resummation of the DL corrections requires the asymptotic form of the one-loop evolution kernel~\cite{Lange:2003ff} in the limit $\omega\to0$,
\begin{align}
    \frac{\dd \tilde{\phi}_B^+(\omega;\mu)}{\dd \ln\mu}
    &\simeq \frac{\alpha_s C_F}{\pi}
    \bigg\{\ln\!\frac{\omega}{m_c}\,
    \tilde{\phi}_B^+(\omega;\mu)
    \nonumber\\[0.2em]
    &\qquad\qquad\quad
    +\omega\int_\omega^\infty\!
    \frac{\dd\omega'}{\omega'^2}\,
    \tilde{\phi}_B^+(\omega';\mu)\bigg\}\,.
\end{align}
Unlike in muon-electron scattering, the asymptotic RG equation features both local and non-local terms, associated with the two  sources of DL corrections arising from soft-gluon and soft-quark exchange, respectively.

The cutoff moment obeys the two-dimensional evolution equation
\begin{align}
\label{eq:Bc:DEkmu}
    \left(\frac{\dd^2}{\dd\ln\kappa\,\dd\ln\mu}
    +\frac{\alpha_s C_F}{\pi} \! \left[\ln\!\frac{m_c}{\kappa} \,\frac{\dd}{\dd\ln\kappa} + 1 \right]\right) \!
    g^+(\kappa;\mu)=0, 
\end{align}
with boundary conditions that are derived along the same lines as in the previous section, but now for a soft system with $n_-k=\omega$ and virtuality $(n_-\ell)(n_+k)=\mu^2$. This yields
\begin{equation}
\label{eq:Bcboundaries}
    g^+(\kappa=m_c;\mu)=1\,,
    \quad
    \tilde{\phi}_B^+(\omega;\mu=\sqrt{m_c^3/\omega})
    =\delta(\omega - m_c)\,.
\end{equation}
At the physical point, the moment in~\eqref{eq:Bc:gplus} depends only on a single variable $z=\frac{\alpha_s C_F}{2\pi}L^2$, and we denote it by $g^+(z)$. Here we derived a new integral representation,
\begin{equation}
\label{eq:Bc:gplus:solution}
    g^+(z) = \frac{2e^{-z}}{\pi^{3/2}}
    \int_{-\infty}^{\infty}\!\dd t\,
    \frac{e^{(t+\sqrt{z/2})^2}}
    {1+\operatorname{erfi}^2(t)}\,,
\end{equation}
where $\operatorname{erfi}$ denotes the imaginary error function. Remarkably, functions of this complexity arise already at DL accuracy. In the asymptotic limit $z\to\infty$, exponential growth from soft-quark exchanges partially cancels against the Sudakov suppression, yielding a function that grows only linearly, $g^+(z)\approx z-1$~\cite{Bell:2024bxg}. Similar expressions for the second endpoint-sensitive moment $g^-(z)$ can be found in App.~\ref{sec:supp:BLCDAs}. An independent calculation confirms the resulting DL of the full soft-overlap form factor through three loops~\cite{Bell:2026ktc}.

\section*{\texorpdfstring
  {Higgs-boson pair production\\ at high energies}
  {Higgs-boson pair production at high energies}}

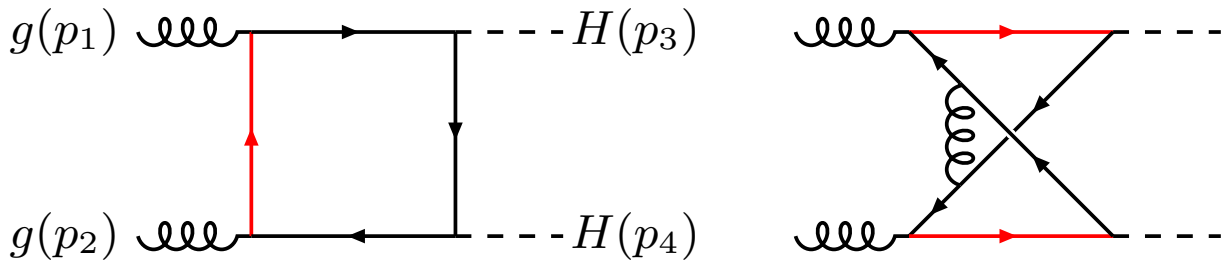
\begin{figure}[t]
    \centering
    \begin{tikzpicture}[scale=0.75, line width=0.70pt]
        \tikzfeynmanset{arrow size=0.75pt}

        \begin{feynman}
            \vertex (gluon-upper) at (-1.15,1.65);
            \vertex (gluon-lower) at (-1.15,-0.15);
            \vertex (upper-left) at (-0.15,1.65);
            \vertex (lower-left) at (-0.15,-0.15);
            \vertex (upper-right) at (1.65,1.65);
            \vertex (lower-right) at (1.65,-0.15);
            \vertex (higgs-upper) at (2.60,1.65);
            \vertex (higgs-lower) at (2.60,-0.15);

            \diagram*{
                (gluon-upper) -- [gluon] (upper-left),
                (gluon-lower) -- [gluon] (lower-left),
                (lower-left) -- [fermion, red] (upper-left)
                -- [fermion] (upper-right) -- [fermion] (lower-right)
                -- [fermion] (lower-left),
                (upper-right) -- [scalar] (higgs-upper),
                (lower-right) -- [scalar] (higgs-lower),
            };
        \end{feynman}
        \node[left] at (gluon-upper) {$g(p_1)$};
        \node[left] at (gluon-lower) {$g(p_2)$};
        \node[right, inner sep=1pt] at (higgs-upper) {$H(p_3)$};
        \node[right, inner sep=1pt] at (higgs-lower) {$H(p_4)$};

        \begin{scope}[xshift=5.8cm]
            \begin{feynman}
                \vertex (two-gluon-upper) at (-1.15,1.65);
                \vertex (two-gluon-lower) at (-1.15,-0.15);
                \vertex (two-upper-left) at (-0.15,1.65);
                \vertex (two-lower-left) at (-0.15,-0.15);
                \vertex (two-upper-right) at (1.65,1.65);
                \vertex (two-lower-right) at (1.65,-0.15);
                \vertex (two-rung-lower) at (0.3,0.3);
                \vertex (two-rung-upper) at (0.3,1.2);
                \vertex (two-higgs-upper) at (2.60,1.65);
                \vertex (two-higgs-lower) at (2.60,-0.15);

                \diagram*{
                    (two-gluon-upper) -- [gluon] (two-upper-left),
                    (two-gluon-lower) -- [gluon] (two-lower-left),
                    (two-upper-left) -- [fermion, red] (two-upper-right)
                    -- [fermion] (two-rung-lower)
                    -- [fermion] (two-lower-left)
                    -- [fermion, red] (two-lower-right),
                    (two-rung-upper) -- [fermion] (two-upper-left),
                    (two-upper-right) -- [scalar] (two-higgs-upper),
                    (two-lower-right) -- [scalar] (two-higgs-lower),
                };
                \draw[decorate, decoration={coil, aspect=0.75, mirror=false,
                    segment length=1.5mm}] (two-rung-lower) -- (two-rung-upper);
                \fill[white] (0.75,0.75) circle[radius=1.2pt];
                \diagram*{
                    (two-lower-right) -- [fermion] (two-rung-upper),
                };
            \end{feynman}
            \node[right] at (two-higgs-upper) {};
            \node[right] at (two-higgs-lower) {};
        \end{scope}
    \end{tikzpicture}
    \caption{Representative DL configurations for $gg\to HH$, with soft on-shell top-quark propagators shown in red.}
    \label{fig:ggHH:box}
\end{figure}

We now apply the method to a process for which a resummation has not previously been achieved. Specifically, we study box-type contributions to Higgs pair production via gluon fusion, $g(p_1)g(p_2)\to H(p_3)H(p_4)$, involving a single closed top-quark loop, see Fig.~\ref{fig:ggHH:box}. We work in the high-energy limit $s\sim|t|\sim|u|\gg m_t^2\sim m_H^2$. After stripping off the gluon polarization vectors, the amplitude can be parametrized in terms of two form factors,
\begin{equation}
 \mathcal A^{\mu\nu}_{ab}=\delta_{ab}X_0 s
 \left[F_1 g_\perp^{\mu\nu}
 +F_2\left(g_\perp^{\mu\nu}
 +2\frac{p_{3\perp}^\mu p_{3\perp}^\nu}{p_T^2}\right)\right]\,,
 \label{eq:hhamp}
\end{equation}
whose high-energy expansion is known analytically through two loops~\cite{Davies:2018qvx}. Here, $g_\perp^{\mu\nu}$ is the metric in the plane transverse to the beam axis, $p_T^2=-p_{3\perp}^2$ is the squared transverse momentum of one of the Higgs bosons, and $X_0=\frac{G_F}{\sqrt{2}}\frac{\alpha_s}{2\pi}T_F$ with $T_F=1/2$. The leading DL of the box contribution are independent of the Higgs mass $m_H$, which we may therefore set to zero. We further introduce $\rho=m_t^2/s$ and $L=\ln 1/\rho$.

In the limit $\rho \to 0$, top-quark mass renormalization generates the leading single-logarithmic corrections~\cite{Jaskiewicz:2024xkd}. DL first appear at subleading power, suppressed by one factor of $\rho$. Their Abelian contribution was computed diagrammatically through three loops in~\cite{Hu:2025hfc}. Already at one loop, any of the four top-quark propagators in the left diagram of Fig.~\ref{fig:ggHH:box} can become soft. At higher orders, several quark and gluon propagators can simultaneously go on-shell, leading to a rapidly growing number of DL configurations. Our method allows for a systematic resummation of these DL, which we illustrate here for the Abelian contribution to $F_1$. The full-colour DL resummation for both form factors will be presented in~\cite{Boer:inpreparation}.

Unlike in the previous examples, the Abelian corrections to $F_1$ involve at most two soft-quark exchanges as we will explain below. Further DL are generated by adding soft-gluon radiation to these diagrams. Interestingly, the four external collinear directions allow for configurations with two disjoint soft-quark propagators that can simultaneously go on-shell. The associated overlap regions have no collinear direction in common, so both incoming-gluon sectors are needed to reconstruct the DL. The starting point of our analysis therefore takes a slightly different form
\begin{align}
 \label{eq:HHF1LOmatching}
 F_{1,\mathrm{box}}(\kappa;\mu)
 &\simeq 8\rho^2\bigg(
 \int_\kappa^{1-\kappa}\dd x\,
 \frac{\phi^{g}_-(x;\mu)}{x\bar x^2}
 \\
 &\qquad\qquad+\frac{\alpha_s C_F}{4\pi} \frac{s}{p_T^2} \bigg[\int_\kappa^1\frac{\dd x}{x}\,
 \phi^{g}(x;\mu)\bigg]^2\bigg)\,, \notag
\end{align}
but it follows similarly from a systematic matching procedure, and setting the remaining momentum regions to their tree-level values (details will be given in~\cite{Boer:inpreparation}). Here, $x$ and $\bar x=1-x$ are the momentum fractions of the top and anti-top quark, respectively. The two terms describe contributions with one and two soft-quark exchanges as illustrated in Fig.~\ref{fig:ggHH:box}. The collinear functions $\phi^g$ and $\phi_-^g$ are defined in App.~\ref{sec:supp:gluonMEs} through matrix elements of leading- and subleading-twist operators,
\begin{align}
 \label{eq:Opm}
 \mathcal{O}_{\rm tw2}^{\mu,a}(\tau) &= \bar\chi_c(0)
    \frac{\slashed n_+}{2}\gamma_\perp^\mu T^a
    \chi_c(\tau n_+)\,,  \\
    \mathcal{O}_\pm^{\mu,a}(\tau)
 &=\bar\chi_c(0)\frac{\slashed{n}_+}{2}
 \big(g_\perp^{\alpha\mu}\pm i\epsilon_\perp^{\alpha\mu}
 \gamma_5\big) T^a i\partial_{\perp\alpha}
 \chi_c(\tau n_+) \,. \nonumber
\end{align}
The fact that both terms contribute an $\mathcal{O}(\rho)$ power correction is readily understood: Each leading-twist matrix element provides one power of $m_t$, such that the product in the second line of \eqref{eq:HHF1LOmatching} scales as $m_t^2$, just like the subleading-twist matrix element in the first line. Additional operators enter at this power but do not contribute to the Abelian DL considered here. The physical form factor follows upon setting $\kappa=\rho$ and $\mu=\sqrt{s}$ as in muon-electron scattering.

The respective asymptotic evolution equation in the limit $x\to0$ takes the form
\begin{equation}
 \frac{\dd\phi^g(x;\mu)}{\dd\ln\mu}
 \simeq \frac{\alpha_s C_F}{\pi}
 \ln x\;\phi^g(x;\mu)+2\,,
 \label{eq:phiminusRGE}
\end{equation}
with a local term describing soft-gluon radiation, and an inhomogeneous term arising from quark-mass-induced one-loop mixing with the pointlike gluon operator.  The situation is similar for $\phi_-^g$, where the inhomogeneity becomes $2\bar x$ in both endpoint limits, and $\ln x$ is replaced by $\ln\bar x$ for $x\to1$. In the absence of quark masses, conformal symmetry implies that the non-local one-loop kernels of the operators~\eqref{eq:Opm} vanish as $x\bar x$ and $x\bar x^2$ for the leading-twist and subleading-twist operator, respectively. Their inverse moments in~\eqref{eq:HHF1LOmatching} are therefore endpoint-finite, which explains why the soft-quark contributions do not iterate in this case. The mass-induced mixing with the leading-twist operator in the evolution of $\phi_-^g$ also turns out to be endpoint-finite.

The leading-order (one-loop) matrix elements, on the other hand, lead to endpoint-sensitive inverse moments. For the leading-twist function, we define 
\begin{align}
 g(\kappa;\mu)
 &\equiv \int_\kappa^1 \! \frac{\dd x}{x}\,
 \phi^g(x;\mu) \,.
 \label{eq:Hgg:Fb}
\end{align}
Taking derivatives with respect to $\ln\kappa$ and $\ln\mu$, we obtain the two-dimensional evolution equation
 \begin{equation}
 \label{eq:DEhgg}
 \left(
 \frac{\dd^2}{\dd\ln\kappa\,\dd\ln\mu}
 -\frac{\alpha_s C_F}{\pi}\ln\kappa\,
 \frac{\dd}{\dd\ln\kappa}
 \right)g(\kappa;\mu)=-2\,,
\end{equation}
which, unlike~\eqref{eq:DEkmu} and \eqref{eq:Bc:DEkmu}, depends only on derivatives of $g$, but not on the function itself.
With the physical boundary conditions
\begin{equation}
    g(\kappa=1;\mu) = 0 \,, \qquad
    \phi^g(x;\mu=m_t/\sqrt{x}) = 0 \,,
\end{equation}
the solution becomes
\begin{equation}
 g(\kappa;\mu)\simeq
 \int_\kappa^1\frac{\dd x}{x}\,
 \frac{1-\exp\left[
  \frac{\alpha_s C_F}{2\pi}\ln x
  \ln\frac{x\mu^2}{m_t^2}
 \right]}
 {-\frac{\alpha_s C_F}{2\pi}\ln x}\,.
\end{equation}
At the physical point, $\kappa=\rho$ and $\mu=\sqrt{s}$, this gives
\begin{align}
 g(z) \simeq\frac{L^2}{2}G(z)\,, \quad
 G(z)={}_2F_2\!\left(1,1;\frac32,2;-\frac z4\right),
 \label{eq:Fbresummed}
\end{align}
where $z=\frac{\alpha_s C_F}{2\pi}L^2$ and $G$ is the same function that determines the DL series in the bottom-quark contribution to the $H \to \gamma \gamma$ amplitude~\cite{Kotsky:1997rq,Liu:2019oav}. For $z\to\infty$, this function behaves as $G(z)\approx \frac{2}{z}(\ln z+\gamma_E)$. 

At DL accuracy, the boundary conditions and their common endpoint evolution imply that the inverse moment in~\eqref{eq:HHF1LOmatching} involving the subleading-twist function $\phi^g_-$ equals $2 g(\kappa;\mu)$.
Eq.~\eqref{eq:HHF1LOmatching} then yields the all-order result
\begin{align}
 \frac{F_{1,\mathrm{box}}}{8\rho^2 L^2}
 &\simeq G(z)+\frac{z}{8}\frac{s}{p_T^2}G^2(z)
 \label{eq:HH:F1:resummed}\\
 =\,&1-\frac{z}{12}\left(1-\frac{3}{2} \frac{s}{p_T^2}\right)
 +\frac{z^2}{180}\left(1-\frac{15}{4} \frac{s}{p_T^2}\right)
 +\mathcal O(z^3)\,. \notag
\end{align}
The result agrees with the literature through two loops~\cite{Davies:2018qvx}, but the three-loop coefficients differ from those of~\cite{Hu:2025hfc}. We have independently calculated the three-loop DL diagrammatically using the Sudakov method and find agreement with our all-order prediction.

Lastly, we note that in contrast to the form factor $F_1$, the \emph{second} inverse moment of the leading-twist operator contributes to $F_2$. Its non-local evolution therefore generates repeated soft-quark exchanges ordered in rapidity and intertwined with soft-gluon radiation, comparable in structure to the general case discussed in the previous section~\cite{Boer:inpreparation}.

\section*{Conclusion}

In this Letter, we have developed a systematic operator-based framework for resumming DL induced by soft-fermion exchange, which generically arises at subleading power in the high-energy expansion. Our approach relates the all-order logarithmic structure of scattering amplitudes to the renormalization of effective operators, without requiring the identification of the relevant dynamical configurations in higher-order diagrams. The underlying physical mechanisms are encoded in the asymptotic evolution kernels of light-ray operators. While soft-gluon radiation gives rise to local logarithmic terms, repeated soft-fermion exchange is encoded in non-local evolution kernels, whose inverse moments would be endpoint-divergent without the introduction of appropriate cutoffs.

This approach paves the way for a systematic treatment of quark-mass corrections to high-energy scattering amplitudes and represents an important step towards understanding the dynamics of soft-overlap contributions in hard-exclusive processes. In particular, we envisage that the same partonic mechanisms encoded in the underlying RG equations will also be relevant for non-perturbative problems, such as \(B\to\pi\) form factors at large recoil. However, extending the framework to these processes requires a more detailed understanding of the corresponding boundary conditions and the related non-perturbative hadronic matrix elements.

\begin{acknowledgments}
We are grateful to Tao Liu for helpful correspondence and discussions on the three-loop calculations of the $gg \to HH$ amplitude. The research of GB, TF and DH was supported by the Deutsche Forschungs\-gemeinschaft (DFG, German Research Foundation) under grant 396021762 - TRR 257. GB and TF were also supported by Germany’s Excellence Strategy – Cluster of Excellence ``Color meets Flavor'', EXC 3107 – Project-ID 533766364. The research of PB was funded by the European Union's Horizon 2020 Research and Innovation Program under the Marie Sk\l{}odowska-Curie grant agreement No.~101146976. The authors acknowledge the use of AI tools (OpenAI Codex, ChatGPT and Anthropic Claude) in developing and carrying out an independent diagrammatic check of the three-loop results for Higgs-boson pair production. The authors take full responsibility for these results.
\end{acknowledgments}

\bibliographystyle{apsrev4-2}
\bibliography{refs}

\newpage
\onecolumngrid
\newpage

\appendix
\setcounter{secnumdepth}{1}

\section{\texorpdfstring{$B_c$}{Bc}-meson LCDA and their endpoint-sensitive inverse moments}
\label{sec:supp:BLCDAs}

\subsection{Definitions}
\label{sec:supp:BLCDADefinitions}

The leading- and subleading-twist two-particle $B$-meson LCDA are defined by matrix elements of light-ray operators in heavy-quark effective theory (HQET),
\begin{align}
  \bra{0}\bar{\mathcal Q}_s(\tau n_-)
  \slashed n_-\gamma_5\mathcal H_v(0)\ket{B(v)}
  &=
  if_Bm_B\int_0^\infty\dd\omega\,
  e^{-i\omega\tau}\phi_B^+(\omega)\,,
  \nonumber\\
  \bra{0}\bar{\mathcal Q}_s(\tau n_-)
  \frac{\slashed n_+\slashed n_-}{2}
  \gamma_5\mathcal H_v(0)\ket{B(v)}
  &=
  -if_Bm_B\int_0^\infty\dd\omega\,
  e^{-i\omega\tau}\phi_B^-(\omega)\,.
\end{align}
Here, $f_B$ is the HQET decay constant, and $v^\mu = (n_+^\mu + n_-^\mu)/2$ is the velocity of the $B$ meson. We use the
gauge-invariant building blocks
\begin{equation}
  \mathcal Q_s=S_n^\dagger q_s\,,
  \qquad
  \mathcal H_v=S_n^\dagger h_v\,,
  \qquad
  \mathcal A_{s,\perp}
  =S_n^\dagger(iD_{s,\perp}S_n)\,,
\end{equation}
where $S_n$ denotes a soft Wilson line along the $n_-$ lightcone. For the $B_c$ meson, the matrix elements can be computed perturbatively in the non-relativistic limit. At tree-level, one has $\phi_B^{+,(0)}(\omega)=\phi_B^{-,(0)}(\omega)=\delta(\omega-m_c)$.

\subsection{Evolution of the endpoint-sensitive first inverse moment of \texorpdfstring{$\phi_B^-$}{phiB-}}
\label{sec:supp:phiMinus}

The one-loop evolution of $\phi_B^-(\omega;\mu)$ includes mixing with the twist-3 three-particle LCDA and mass-induced mixing with $\phi_B^+(\omega;\mu)$~\cite{Bell:2008er,Descotes-Genon:2009jif}. In the $\omega\to0$ limit, the equations of motion allow us to express the relevant three-particle contribution in terms of two-particle LCDA. Retaining only terms that contribute DL to the first inverse moment gives~\cite{Bell:2026ktc}
\begin{align}
  \frac{\dd\phi_B^-(\omega;\mu)}{\dd\ln\mu}
  &\simeq\frac{\alpha_s C_F}{\pi}\bigg[
  \ln\frac{\omega}{\mu}\,\phi_B^-(\omega;\mu)
  +\int_\omega^\infty\frac{\dd\omega'}{\omega'}\,\phi_B^-(\omega';\mu)\bigg]
  \nonumber\\
  &\quad+\frac{\alpha_s}{\pi}\bigg(C_F-\frac{C_A}{2}\bigg)
  m_c\int_\omega^\infty\frac{\dd\omega'}{\omega'^2}\,\phi_B^+(\omega';\mu)
  +\frac{\alpha_s C_A}{2\pi}\int_0^\infty
   \frac{\dd\omega'}{\omega'}\,\phi_B^+(\omega';\mu)\,,
\end{align}
which features local and non-local terms, mixing effects and non-Abelian contributions. Note that the non-local terms scale as $\mathcal{O}(\omega^0)$ for $\omega \to 0$, as expected from conformal symmetry. Its first inverse moment is therefore logarithmically divergent, reflecting repeated soft-quark exchanges. After subtracting the same Sudakov factor as for $\phi_B^+$, the cutoff first inverse moment
\begin{equation}
\label{eq:gm}
    g^-(\kappa;\mu)\equiv
    \int_\kappa^\infty\dd\omega\frac{m_c}{\omega}
    \tilde{\phi}_B^-(\omega;\mu)
\end{equation}
obeys the DL evolution equation
\begin{equation}
  \left[\frac{\dd^2}{\dd\ln\kappa\,\dd\ln\mu}
  +\frac{\alpha_s C_F}{\pi}
   \left(\ln\frac{m_c}{\kappa}\frac{\dd}{\dd\ln\kappa}+1\right)\right]g^-(\kappa;\mu)
  =-\frac{\alpha_s C_F}{\pi}\left[\left(1-\frac{C_A}{2C_F}\right)g^+(\kappa;\mu)
   +\frac{C_A}{2C_F}\right] \,.
\end{equation}
The constant on the right-hand side arises from the endpoint-finite first inverse moment of $\tilde{\phi}_B^+$. As for $g^+$, we impose the physical boundary conditions
\begin{equation}
    g^-(\kappa=m_c;\mu)=1\,,
    \qquad
    \tilde{\phi}_B^-(\omega;\mu=\sqrt{m_c^3/\omega})
    =\delta(\omega - m_c)\,.
\end{equation}
At the physical point, both cutoff moments depend only on $z=\frac{\alpha_s C_F}{2\pi}L^2$, with $L=\ln(2\gamma)$. The solution for $g^-(z)$ can be expressed in terms of $g^+(z)$ from \eqref{eq:Bc:gplus:solution} as
\begin{equation}
  g^-(z)=1-\frac{C_A}{C_F}+\frac{C_A}{C_F}g^+(z)
  -\left(1-\frac{C_A}{2C_F}\right)z
  \int_0^1\dd t\,\ln(1-t)\,e^{-zt(1-t)}g^+(zt^2)\,.
\end{equation}
We have checked the perturbative expansions of both integral representations against the iterative solution of the evolution equations in~\cite{Bell:2026ktc} through $\mathcal{O}(z^{30})$. For $z\to\infty$, we recover the asymptotic behaviour obtained in~\cite{Bell:2024bxg} using the method of regions,
\begin{equation}
  g^-(z)\approx(z-1)\bigg[\frac{C_A}{C_F}
  +\left(1-\frac{C_A}{2C_F}\right)(\ln z+\gamma_E)\bigg]
  -\frac{C_A}{2C_F}\,,
\end{equation}
where in the notation of~\cite{Bell:2024bxg}, $g^+(z)=G_1(z)$ and $g^-(z)=2G_1(z)-1+G_{2b}(z)/(2N_cC_F)$.

\section{Gluon matrix elements}
\label{sec:supp:gluonMEs}

For an incoming gluon with momentum $p_1^\mu=\sqrt{s}\,n_-^\mu/2$, we define the leading-twist collinear function entering~\eqref{eq:HHF1LOmatching} as
\begin{align}
\label{eq:phig}
    \langle 0| \mathcal{O}_{\rm tw2}^{\mu,a}(\tau) |g^b(p_1,\varepsilon)\rangle 
    = \delta^{ab}\frac{g_s T_F m_t}{8\pi^2}
    \sqrt{s}\,\varepsilon_\perp^\mu
    \int_0^1 \dd x\,e^{-ix\tau\sqrt{s}}
    \phi^g(x;\mu) \,.
\end{align}
For the subleading-twist operators in~\eqref{eq:Opm},
we use $\epsilon_\perp^{\alpha\mu}
=\epsilon^{\alpha\mu\rho\sigma}n_{+\rho}n_{-\sigma}/2$, with $\epsilon^{0123}=+1$. The corresponding collinear functions are defined by
\begin{align}
 \langle 0|\mathcal{O}_\pm^{\mu,a}(\tau)|g^b(p_1,\varepsilon)\rangle
 =\delta^{ab}\frac{g_s T_F m_t^2}{8\pi^2}
 \sqrt{s}\,\varepsilon_\perp^\mu
 \int_0^1 \dd x\,e^{-ix\tau\sqrt{s}}\phi^g_\pm(x;\mu)\,.
 \label{eq:phipm}
\end{align}
We use the charge-conjugation relation
$\phi_\pm^g(x;\mu)=-\phi_\mp^g(\bar x;\mu)$
to eliminate $\phi_+^g$ in~\eqref{eq:HHF1LOmatching}.

\end{document}